# Field normalization in research evaluation: Reflections on linear and nonlinear methods

**Xing Wang**[a, b, *]

[a]School of Information, Shanxi University of Finance & Economics, 030006 Taiyuan, China
[b]Shanxi Key Laboratory of Data Element Innovation and Economic Decision Analysis, 030006 Taiyuan, China

[*]Corresponding author. Email: wangxing@sjtu.edu.cn

**Abstract** In recent years, the issue of whether nonlinear normalized citation counts obtained through nonlinear field normalization methods can be added has attracted increasing attention in the theoretical and practical communities of research evaluation. This paper systematically identifies and analyzes several important issues surrounding linear and nonlinear normalization methods that have emerged in recent years. The core argument of this paper is that the question of whether nonlinear normalized citation counts can be added is fundamentally a mathematical and scientific issue—one that is independent of the magnitude of the error introduced by adding such nonlinear normalized citation counts, independent of whether peer review scores are adopted as a benchmark for evaluating such errors, and independent of the document types selected for analysis. In addition, this paper also analyzes several related issues, including whether peer review assessments can serve as the criterion for evaluating the effectiveness of normalization, the dilemma concerning the use of linear and nonlinear normalization methods in research evaluation practice, and the changing correlation between linear and nonlinear normalization indicators when different document types are considered. We hope that the analyses presented in this paper will help researchers and practitioners in the field of research evaluation use field normalization methods more scientifically and appropriately in the future, thereby avoiding the continued misuse of nonlinear field normalization methods.

# 1. Introduction

The story of this paper begins with my 2024 article published in the *Journal of Informetrics*, titled “The misuse of the nonlinear field normalization method: Nonlinear field normalization citation counts at the paper level should not be added or averaged” (hereafter referred to as Wang (2024)). Wang (2024) classified the existing main citation normalization methods into linear normalization methods (e.g., mean-based method and z-score method) and nonlinear normalization methods (e.g., percentile rank method and logarithmic transformation method), and mathematically proved why nonlinear normalized citation counts obtained using nonlinear normalization methods cannot be added.

We are pleased that Wang (2024) has attracted the attention of the academic community and sparked a series of insightful follow-up discussions (e.g., Haunschild & Bornmann, 2025; Shen et al., 2025; Tang, 2025, 2026; Wang, 2025; Wang & Zhang, 2025). As the author of Wang (2024) and one of the participants in these subsequent discussions, I have organized the remainder of this paper around four key questions, through which I would like to share several reflections on linear and nonlinear field normalization methods. Many of these reflections are also intended as a response to the most recent discussion paper—Shen et al. (2025).

We also hope that these four questions will encourage more scholars in the field to join this ongoing discussion, which touches upon the fundamental computational foundations of informetrics and research evaluation, and to engage collectively in exploring possible answers to these questions.

# 2. Does a small error justify adding nonlinear normalized citation counts

Both Shen et al. (2025) and the earlier paper by Haunschild & Bornmann (2025) seem to imply a similar viewpoint: that peer review scores of papers could be used as a benchmark or external criterion. If nonlinear normalized citation counts show a high correlation with this benchmark (i.e., peer review scores), then it suggests that the error introduced by the nonlinear normalized citation counts is small. Consequently, adding such nonlinear normalized citation counts would not be considered a misuse and would therefore be acceptable.

However, our viewpoint differs fundamentally from the one described above. We argue that nonlinear normalized citation counts are theoretically not additive, regardless of the magnitude of the error they introduce. Adding nonlinear normalized citation counts would violate the fundamental prerequisite for arithmetic operations, namely, performing arithmetic operations requires that the measurement unit of the data (in the context of this paper, each citation count) must be equidistant. The procedure of implementing a nonlinear normalization transformation is a non-equidistant transformation; consequently, each citation count of the nonlinear normalized citation counts obtained through such a transformation is no longer equidistant. Therefore, such nonlinear normalized citation counts cannot be added. For this argument, we have provided a detailed and rigorous mathematical proof in our latest paper (Wang & Zhang, 2025).

The question of whether nonlinear normalized citation counts can be added and the magnitude of the error they introduce are two distinct issues. In fact, we have never avoided addressing the issue of the magnitude of the error resulting from adding nonlinear normalized citation counts. A recent study shows that, for several commonly used nonlinear normalized citation counts—including percentile rank scores, logarithmic z scores, and logarithmic m scores—all the errors resulting from summation are relatively small (Tang, 2025)[1]. Nevertheless, despite these relatively small errors, we maintain that such nonlinear normalized citation counts should not be added.

Furthermore, the question of whether nonlinear normalized citation counts can be added may lead to deeper reflections on the disciplinary nature of informetrics itself. If informetrics is regarded as a science, then nonlinear normalized citation counts clearly should not be added, for the same reason stated above: adding them violates the fundamental prerequisite of arithmetic operations. If, however, we accept the summation of nonlinear normalized citation counts merely because the resulting error is small, can informetrics still be considered a science? We invite colleagues in the field to engage in further discussion on this issue.

## 3. Can peer review assessments serve as the criterion for evaluating the performance of citation normalization indicators

In Section 2, we referred to the viewpoint of Shen et al. (2025) and Haunschild & Bornmann (2025), who propose that “peer review scores of papers can be used as a benchmark or external criterion for citation normalization indicators.” Here, we need to clarify what peer review scores are actually a benchmark or external standard for. We believe that a paper’s peer review score can indeed serve as a criterion or benchmark for assessing the research quality of that paper. However, using peer review scores as the criterion for evaluating the performance of citation normalization indicators (that is, using peer review scores as the criterion for assessing the effectiveness of citation normalization) is inherently problematic and debatable. Consequently, the error magnitude of nonlinear normalized citation counts calculated on the basis of such a criterion is also questionable and open to debate. The reasons are as follows.

The peer review score of a paper measures the research quality of the paper, including multidimensional aspects such as solidity/plausibility, novelty, and societal value (Aksnes et al., 2019; Thelwall et al., 2023), whereas the normalized citation count of a paper measures its impact after normalization. First, the research quality of a paper is not equivalent to its impact. Second, and most importantly, the peer review score of a paper does not capture anything related to its normalization (e.g., the effectiveness of normalization). In other words, peer review does not concern the normalization of citation data at all. Therefore, using peer review scores as the criterion for judging whether citation normalization indicators perform well (or whether normalization is effective) is logically problematic. As a further implication, if peer review scores are used as the benchmark for nonlinear normalization indicators, then the error magnitude of the resulting nonlinear normalized citation counts is also questionable or logically problematic.

Additionally, two further points need to be clarified or emphasized:

First, although we believe that peer review scores can serve as a benchmark or criterion for assessing paper quality, this does not mean that peer review scores can be used as the criterion for judging whether nonlinear normalized citation counts can be added. The reasons for this have already been explained in detail in Section 2. Essentially, “whether nonlinear normalized citation counts can be added” is a mathematical and scientific issue. It is independent of peer review scores as a criterion of paper quality, and it is also unrelated to the magnitude of errors introduced by citation normalization transformations.

Second, as an evaluation method, peer review assessment has its own inherent limitations. For example, the viewpoints of peer reviewers are subjective, their knowledge is limited, and the reviewer selection process itself involves subjectivity. Therefore, even if we acknowledge that peer review scores can serve as a benchmark or criterion for assessing paper quality, we consider that peer review as an evaluation method remains imperfect.

## 4. What should serve as the criterion for evaluating the performance of field normalization indicators? Reflections on a dilemma

In Section 3, we analyzed why peer review scores cannot serve as the criterion for evaluating the performance of field normalization indicators. Following this discussion, a natural question arises: what, then, should be regarded as the criterion for evaluating the performance of field normalization indicators? To answer this question, we need to start with the ideal goal of field normalization, that is, we need to clarify the purpose for which field normalization indicators are employed.

The purpose of using field normalization indicators, or in other words, the ideal goal of field normalization, is “to effectively suppress the field bias of raw citation counts and thus make normalized citation counts independent of field, allowing for a fair comparison of the research impact of papers from different fields.” Therefore, whether a field normalization indicator (or method) can effectively suppress the field bias of raw citation counts and make normalized citation counts independent of field, thereby enabling a fair comparison of normalized citation impact across different fields, should be regarded as the criterion for judging its performance. In essence, evaluating the performance of field normalization indicators is fundamentally an evaluation of their normalization effectiveness.

At present, based on the above ideal goal of field normalization, the academic community has proposed several methods for evaluating the performance of field normalization indicators, or equivalently, for testing their normalization effectiveness (Bornmann & Marx, 2018). Examples include the fairness test method (Radicchi et al., 2008), the intra-class correlation coefficient (ICC) test method (Leydesdorff & Bornmann, 2011), and the inequality due to differences in citation practices (IDCP) test method (Crespo et al., 2013; Li & Ruiz-Castillo, 2013). These testing methods also give rise to a dilemma concerning “the choice and use of linear versus nonlinear normalization indicators.” In the following, we take the fairness test method—which is one of the most frequently used and most easily understood methods—as an example. Starting from a brief introduction of the fairness test method, we gradually derive this dilemma and present our reflections on it.

The fairness test method is divided into the following two specific approaches. The first approach is the top z% approach, which examines the normalization effectiveness of the normalization method (or indicator) from a numerical quantitative perspective. This approach first ranks all papers from all fields in descending order according to their normalized citation counts and then extracts the top z% of all papers. Next, it calculates the proportion of papers in each field that fall into the top z%. If the normalization method is fair and effective, the proportion for all fields should be z%, because this proportion should not depend on the specific field to which the paper belongs but only relate to the number of papers in the field to which the paper belongs. The closer the proportion of each field is to z%, the more effective the normalization method is.

The second approach is the probability distribution plots approach, which examines the normalization effectiveness of the normalization method from a graphical perspective. Under this approach, if the normalization method is fair and effective, it should make all normalized citation distributions of different fields coincide with the same distribution. The closer the normalized citation distribution curves of different fields are to each other, the more effective the normalization method is.

Clearly, from the perspective of achieving the ideal goal of field normalization (i.e., effectively suppressing the field bias of raw citation counts, thereby making normalized citation counts independent of field and allowing for a fair comparison of the research impact of papers from different fields), the percentile rank method is an ideal normalization method because its definition itself conforms to the idea of the fairness test method—the top z% approach. That is, the percentile rank method is a normalization method designed from the final normalization effectiveness, i.e., the final ideal goal of normalization. Similarly, the reverse engineering method (Radicchi & Castellano, 2012) is also an ideal normalization method because its definition itself also conforms to the idea of the fairness test method—the probability distribution plots approach.

This situation will bring a dilemma regarding the use of field normalization methods. On the one hand, the percentile rank method and the reverse engineering method both have the ideal normalization effectiveness because they themselves are designed from the final ideal goal of field normalization. On the other hand, however, the normalized citation counts at the paper level obtained using the percentile rank method or the reverse engineering method, which are nonlinear normalization methods, cannot be added or averaged. Therefore, the percentile rank method and the reverse engineering method naturally cannot be used for research evaluation at aggregation levels, which represent the most common scenario in research evaluation practice.

One possible compromise for addressing this dilemma is to use the optimization-based linear method proposed by Zhang et al. (2015). Inspired by the idea of the reverse engineering method, this method is also designed based on the final goal of field normalization and therefore also has good normalization effectiveness. Furthermore, because it is a linear field normalization method, it can naturally be used in research evaluation at aggregation levels.

However, the greatest shortcoming of the optimization-based linear method is that its algorithmic process is too complicated and difficult to apply in practical research evaluation activities. Moreover, because the shape changes of the normalized citation distribution curves via a linear transformation are not as flexible as those via a nonlinear transformation, the normalized citation distribution curves via the optimization-based linear method cannot completely coincide with the reference distribution curve (Zhang et al., 2015). Consequently, the optimization-based linear method does not show decisive advantages over the mean-based method, which is another major shortcoming of this linear normalization method. Nevertheless, the slight advantage of the optimization-based linear method, which was designed based on the final goal of field normalization, over the mean-based method exactly implies that the mean-based method also has good normalization effectiveness.

Some scholars believe that because citation distributions are usually skewed, the median is a more appropriate measure of central tendency than the arithmetic mean, that the median-based method is therefore more reasonable than the mean-based method, and that it should be used instead in field normalization. However, the performance of a field normalization method should be judged by its normalization effectiveness—that is, whether it achieves the final ideal goal of field normalization by effectively suppressing the field bias of raw citation counts and making normalized citation counts independent of field—rather than by whether it uses a particular measure of central tendency. There is no theoretical basis for concluding that using a better measure of central tendency results in better normalization effectiveness. In fact, the median of citation data is usually smaller than the arithmetic mean. If the median-based method is used, highly cited papers located in the upper tail of the citation distribution will be divided by a value that is smaller than the arithmetic mean, and thus the field advantage of these highly cited papers cannot be effectively suppressed.

In summary, after considering normalization effectiveness, algorithmic complexity, and the intended application scenarios of a field normalization method—including whether it can be applied at the aggregation level—I believe that the mean-based method, as a linear normalization method, may already be a very good normalization method for research evaluation practice. More importantly, it appears to offer a reasonable compromise among the competing requirements that underlie the dilemma of field normalization.

## 5. Are document types relevant to whether nonlinear normalized citation counts can be added? Some reflections on the role of document types

Shen et al. (2025) investigated the influence of document types on the correlation between the linear normalized indicator, the Category Normalized Citation Impact (hereafter referred to as the CNCI), and the nonlinear normalization indicator, the Average Percentile (hereafter referred to as the AP). They found that compared with including all document types, restricting the analysis to only the “Article” and “Review” document types substantially increased the correlation between the linear indicator CNCI and the nonlinear indicator AP, with the correlation coefficient exceeding 0.8. This finding is intriguing. We summarize our reflections on this finding in the following three points.

First, we would like to clarify a core argument: even when limiting analyses to “Articles” and “Reviews” yields a strong correlation between the CNCI and AP indicators (meaning that the error introduced by adding nonlinear percentile rank scores is relatively small if the linear CNCI indicator is treated as a benchmark), this does not mean that a small error justifies the addition of nonlinear normalized citation counts. The reasons why nonlinear normalized citation counts cannot be added have already been explained in Section 2 and will not be repeated here. Fundamentally, whether nonlinear normalized citation counts can be added is a mathematical or scientific issue. This mathematical property is entirely independent of the document types selected for calculating either linear or nonlinear normalization indicators. In our view, document types should not be regarded as a factor in determining whether nonlinear normalized citation counts can be added.

Second, undeniably, the study by Shen et al. (2025) is in itself both interesting and meaningful. In particular, the findings are intriguing: when all document types are considered, the correlation between the linear CNCI indicator and the nonlinear AP indicator is low, whereas when only the “Article” and “Review” document types are considered, the correlation between the CNCI and AP indicators becomes high. This naturally raises an important question: why does this phenomenon occur? At present, the deeper reasons underlying this result remain unknown.

In fact, Tang (2025, 2026) conducted studies similar to that of Shen et al. (2025) and also found the similar phenomenon. Notably, Tang (2026) not only examined the effect of document type alone on the correlation between the CNCI and AP indicators but also systematically investigated the effects of numerous other factors—including publication time windows, field classification schemes, sample sizes, and indicator calculation methods (e.g., summation versus averaging)—on the correlation between the CNCI and AP indicators. Consequently, more interesting results were obtained, although the underlying reasons for these results also remain unknown.

Regarding the intriguing phenomenon reported in the studies by Shen et al. (2025) and Tang (2025, 2026)—namely, that the correlation between the CNCI and AP indicators is low when all document types are included but becomes very high when only the “Article” and “Review” document types are considered—we provide an exploratory analysis of the possible reasons for this phenomenon from a macroscopic perspective[2]. To improve the readability and flow of the main text, we have placed this relatively complex, mathematically oriented analysis in the Appendix.

In summary, Shen et al. (2025) and Tang (2025, 2026) have conducted highly meaningful and intriguing studies. We have also attempted to provide an exploratory interpretation of some of their intriguing findings. However, the deeper reasons behind these findings still require further exploration and discussion within the bibliometrics community.

Third, although Shen et al. (2025) conducted a valuable and insightful study, we believe that the statement quoted in their paper—“It has been established in the bibliometric research evaluation practice to consider only articles and reviews in evaluative bibliometrics (van Raan, 2014)”—deserves further discussion.

It is widely recognized that conference papers occupy a central position in computer science, serving as the primary venue for publication in this field. Likewise, letters are also an important vehicle for scholarly communication; historically, many significant scientific discoveries and research contributions with substantial impact on their respective fields were initially published in the form of letters. Therefore, the practice of considering only “Article” and “Review” in research evaluation while excluding other important document types, such as conference papers and letters, may warrant further examination. Moreover, it is worth noting that the study by van Raan (2014), cited by Shen et al. (2025), did not restrict its analysis to “Article” and “Review” alone. On the contrary, van Raan (2014) considered several other important document types, including conference papers, letters, and notes.

We emphasize the importance of conference papers, letters, and other major document types not only because they are indeed significant document types in academia, but also because excluding them from research evaluation may cause us to overlook some potentially interesting findings. For example, Tang (2026) found that, when considering letters alone or conference papers alone, under certain field classification schemes and sample sizes, the correlation between the CNCI and AP indicators was not particularly strong (see Table 5.3, Figure 5.3, and Figure 5.4 in that paper).

## 6. Conclusions

This paper brings together a number of reflections that the author has developed over the years regarding several important issues surrounding linear and nonlinear normalization methods.

The core argument of this paper is that the question of whether nonlinear normalized citation counts can be added is fundamentally a mathematical and scientific issue—one that is independent of the magnitude of the error introduced by adding such nonlinear normalized citation counts, independent of whether peer review scores are adopted as a benchmark for evaluating such errors, and independent of the document types selected for analysis. In addition, this paper also analyzes several related issues, including whether peer review assessments can serve as the criterion for evaluating the effectiveness of normalization, the dilemma concerning the use of linear and nonlinear normalization methods in research evaluation practice, and the changing correlation between linear and nonlinear normalization indicators when different document types are considered.

We hope that the analyses presented in this paper can serve as a starting point for further discussion and stimulate broader scholarly engagement with issues related to linear and nonlinear normalization methods, as well as the underlying computational foundations of informetrics and research evaluation. At the same time, we also hope that these analyses may contribute to making the discipline of informetrics more “scientific” and facilitating its future development. In particular, we hope that a clearer understanding of the properties and limitations of nonlinear normalization methods will help prevent their inappropriate use in both informetric research and research evaluation practice.

## Acknowledgment

This research was supported by the MOE (Ministry of Education in China) Project of Humanities and Social Science (Project No. 22YJCZH180).

## Endnotes

[1] In Tang (2025), the magnitude of these errors was evaluated using several additive linear normalization methods (e.g., the mean-based method, the median-based method, and the z-score method) as benchmarks.

[2] We adopt a macroscopic analysis because the studies by Shen et al. (2025) and Tang (2025, 2026) involve large-scale datasets containing a very large number of underlying data points, making it extremely difficult to trace the analysis back to the raw citation counts of each individual paper at the microscopic level.

## Appendix: Why does the correlation between the CNCI and AP indicators change when different document types are included

Regarding the intriguing phenomenon reported in the studies by Shen et al. (2025) and Tang (2025, 2026)—namely, that the correlation between the CNCI and AP indicators is low when all document types are included but becomes very high when only the “Article” and “Review” document types are considered—we provide an exploratory analysis of the possible reasons for this phenomenon.

To facilitate the presentation of this analysis, we first define the CNCI score and the AP score of a university as follows.

The $m$-score of a paper is defined as $x/e$, where $x$ is the raw citation count of the paper and $e$ is the expected citation count of the paper (i.e., the average citation count of papers with the same subject, publication year, and document type as the given paper). The CNCI score of a university is defined as the average $m$-scores of all papers authored by researchers affiliated with the university:

$$\frac{1}{n}\sum_{i=1}^{n}\frac{x_i}{e_i}, \tag{1}$$

where $n$ is the total number of papers published by the university.

The percentile rank score $y$ of a paper is defined such that $y\%$ of the papers with the same subject, publication year, and document type as the given paper have citation counts that are (at or) below the raw citation count $x$ of the given paper. The AP score of a university is defined as the average percentile rank scores of all papers authored by researchers affiliated with the university:

$$\frac{1}{n}\sum_{i=1}^{n} y_i , \tag{2}$$

where $n$ is the total number of papers published by the university.

The change in the correlation between the CNCI and AP indicators may be understood as follows (the reason for this change in correlation is explained in as accessible a manner and with as intuitive examples as possible).

Suppose that we initially consider only the two document types “Article” and “Review”. At this stage, the correlation between the CNCI and AP indicators is high. Intuitively, this can be understood that the $m$-score ($x/e$) and the percentile rank score ($y$) of individual papers approximately maintain a relatively fixed proportional relationship. For example, if $x_1/e_1$ is a relatively high value, then $y_1$ is also likely to be a relatively high value. Likewise, if $x_2/e_2$ is a relatively low value, then $y_2$ is also likely to be a relatively low value.

However, when all document types are considered, a considerable number of documents, such as meeting abstracts, book reviews, and editorials, are introduced into the sample. These documents generally have very low citation counts, including a large proportion of zero-citation papers. When these numerous low-citation and zero-citation papers are dispersed across various fields, they actually lower the average citation count of their respective fields; that is, they reduce the expected citation count $e$ in Equation (1). For example, when a large number of low-citation and zero-citation papers (such as meeting abstracts, book reviews, and editorials) are added to the field to which paper 1 belongs, the expected citation count $e_1$ decreases accordingly. Given that the raw citation count $x_1$ remains unchanged, the ratio $x_1/e_1$ becomes higher than before (provided that $x_1$ is not zero).

Meanwhile, if paper 1 itself is a low-citation paper, then its corresponding percentile rank score $y_1$, which reflects its positional information, may remain relatively unchanged or change slightly. This is because $y_1$ remains near the lower end of the citation distribution regardless of whether these low-citation or zero-citation papers are included.

Therefore, for the same paper, after the introduction of low-citation and zero-citation papers such as meeting abstracts, book reviews, and editorials, on the one hand, its $x_1/e_1$ increases compared with before, while on the other hand, its $y_1$ changes little. As a result, the previously fixed proportional relationship between $x_1/e_1$ and $y_1$ is disrupted. We believe that this disruption may be one possible reason for the low correlation between the CNCI and AP indicators when all document types are considered.

Furthermore, the numbers of newly introduced documents, such as meeting abstracts, book reviews, and editorials, vary considerably across universities. Consider an extreme scenario for ease of understanding: for universities with few or none of these documents, the original fixed proportional relationship between $x/e$ and $y$ remains largely unchanged; in contrast, for universities containing large numbers of these low-citation documents, the original fixed proportional relationship between $x/e$ and $y$ is disrupted in the manner described above. Consequently, different universities may exhibit different proportional relationships between the two quantities. When all universities are analyzed together, these heterogeneous relationships make it difficult for the CNCI and AP indicators to exhibit a strong linear correlation. Therefore, differences across universities in the proportions of newly introduced documents, such as meeting abstracts, book reviews, and editorials, may also contribute to the low correlation between the CNCI and AP indicators when all document types are considered.